\documentclass[12pt]{article}
\usepackage{graphicx,psfrag,epsf}
\usepackage{enumerate}
\usepackage[sort]{natbib}
\usepackage{graphicx}%
\usepackage{multirow}%
\usepackage{amsmath,amssymb,amsfonts}%
\usepackage{amsthm}
\usepackage{mathrsfs}%
\usepackage[title]{appendix}%
\usepackage{subfiles}
\usepackage[table,xcdraw]{xcolor}%
\usepackage{textcomp}%
\usepackage{manyfoot}%
\usepackage{booktabs}%
\usepackage{algorithm}%
\usepackage{algorithmicx}%
\usepackage{algpseudocode}%
\usepackage{listings}%
\usepackage{float}
\usepackage{subcaption}
\usepackage{ifthen}
\usepackage{subcaption}
\usepackage{longtable}
\usepackage{array}
\usepackage{makecell}
\usepackage{longfigure}
\usepackage{dblfloatfix}
\usepackage{graphicx}
\usepackage{subcaption}
\usepackage{url}
\usepackage{doi}
\usepackage{booktabs}
\usepackage{lscape}
\usepackage{verbatim}
\usepackage{rotating} 
\usepackage{subfiles}
\usepackage{hyperref}
\usepackage{xr}
\usepackage{bm}
\usepackage{enumitem}
\usepackage{etoolbox}
\usepackage{extarrows}
\usepackage{tikz}
\usetikzlibrary{decorations.pathreplacing, arrows.meta}
\usepackage{hyperref}
\usepackage{url}     
\usetikzlibrary{shapes.geometric, arrows.meta, positioning, calc}
\setcitestyle{authoryear,round,semicolon,aysep={,},yysep={,}}
\usepackage{placeins}

\newcommand{\blind}{0}
\makeatletter

\newcommand{\Rmnum}[1]{\expandafter\@slowromancap\romannumeral #1@}

\theoremstyle{thmstyleone}%
\newtheorem{theorem}{Theorem}
\newtheorem{proposition}{Proposition}
\theoremstyle{remark}

\theoremstyle{assumption}

\theoremstyle{thmstyletwo}%
\newtheorem{example}{Example}%

\theoremstyle{thmstylethree}%

\hypersetup{
  hidelinks,
  pdftitle={Two-sample testing with hidden pairing: calibration and detection},
  pdfauthor={Dandan Hang, Yanlin Tang, Roulin Wang, Xueqin Wang}
}

\begin{document}
\def\spacingset#1{\renewcommand{\baselinestretch}%
{#1}\small\normalsize} \spacingset{1}

\if0\blind
{
  \title{Two-sample testing with hidden pairing: calibration and detection}

  \author{Dandan Hang, Yanlin Tang\thanks{
    Corresponding author: Yanlin Tang, yltang@fem.ecnu.edu.cn, KLATASDS-MOE, School of Statistics, East China Normal University, Shanghai, China, 200062. \\
    All authors equally contributed to this work and are listed in the alphabetic order.}\hspace{.2cm}\\
    KLATASDS-MOE, School of Statistics, East China Normal University\\
    Roulin Wang, Xueqin Wang\\
    International Institute of Finance/Department of Statistics and Finance\\
    School of Management, University of Science and Technology of China}
    \date{}
  \maketitle
} \fi

\if1\blind
{
  \bigskip
  \bigskip
  \bigskip
  \begin{center}
    {\LARGE\bf Two-sample testing with hidden pairing: calibration and detection}
\end{center}
  \medskip
} \fi
\bigskip
\begin{abstract}

Two unordered lists of repeated measurements reveal the margins but hide the dependence within subjects. For bounded kernel features, finite-sample validity over every coupling permits minimax detection in kernel mean distance at the inverse square root of sample size. On finite alphabets and in smooth submodels, requiring null rejection to approach the nominal level over open sets of common marginal drifts and symmetric couplings forces average power against opposite shifts at that rate to approach the same level. Studentized block tests attain this stronger calibration at a slower detection rate. On a binary local path, block power at four million pairs was 28 to 32 per cent against a limit of 41 per cent. The spectral covariance bound is attainable exactly when the feature law is symmetric about its mean. Transport calibration is asymptotically valid over couplings of each fixed marginal. With the indicator kernel on three equiprobable categories, it achieves 91 per cent of the possible reduction in the 95 per cent Gaussian cutoff. In a five-dimensional rotation with 300 pairs, changing only the cutoff added 3.4 to 5.2 percentage points of estimated power. Glucose counts after linkage removal still force threshold crossings in both directions.

\end{abstract}

\noindent%

\spacingset{1.45}

\section{Introduction}\label{sec:intro}

Suppose a binary response, coded zero or one, is recorded twice for
each subject and the identifiers linking the two lists are lost.
The lists still give the difference in success counts, but the number of subjects who changed response is hidden. Under equal margins for a subject's two responses \(U,V\), the variance of the difference \(U-V\) is the probability of such a change \(\text{pr}(U\neq V)\), as \((U-V)^2=  1\{U\ne V\}\). Thus, the variance of the change can vary with the coupling even when the marginal success probabilities are fixed. Can a test protect against every admissible value of this unknown
variance and still detect a small shift in either direction?

The answer depends on whether the null rejection probability must converge to \(\alpha\) or merely be bounded above by \(\alpha\). Requiring asymptotic exactness can rule out the ability to detect root-\(N\) shifts in both directions, whereas allowing conservative tests can make such detection possible. The intuition comes from a finite-sample result: if the rejection probability equals \(\alpha\) on an open set of positive symmetric binary joint tables, then the rejection probabilities at any pair of reversed counts \((k,l)\) and \((l,k)\) must average \(\alpha\) (Supplement Lemma~S3). A gain in one direction is offset by a loss in the other. Theorem~\ref{thm:main-finite-alphabet} extends this trade-off to opposite root-\(N\) shifts under asymptotic exactness over open sets of common marginal drifts and symmetric couplings.

Links between measurements can be lost in device studies \citep{wang2022paired}
and categorical surveys \citep{MontgomeryEtAl2019}. For such broken
random samples \citep{DeGrootGoel1980,BaiHsing2005},
\citet{wang2022paired} test equality of means by splitting or subsampling.
We study changes in the marginal distributions, which may differ in
shape even when their means agree. Known-pair methods use within-subject contrasts \citep{McNemar1947,ChenEtAl2022PairedHomogeneity,DitzhausGaigall2022};
ordinary energy and kernel calibrations assume independent groups
\citep{szekely2013,G2012AKernel,Sejdinovic2013}. Removing the links
does not make the lists independent. Negative association can inflate
the rejection probability of an independence rule, and the coupling
need not be consistently estimable from one growing cohort.

We first investigate how calibration requirements affect the detection of small differences between marginal distributions. Under uniform level control over all couplings, we show that a full-sample concentration test achieves the minimax detection rate \(N^{-1/2}\) in kernel mean distance for bounded features. The picture changes under asymptotic similarity, which requires the null rejection probability to converge to exactly \(\alpha\). We prove that, on finite alphabets, this stronger requirement prevents nontrivial average power against opposite \(N^{-1/2}\) shifts over open families of common marginal drifts and symmetric couplings. The restriction also extends to smooth continuous distributions, but can be avoided under suitably restricted covariance structures. These results reveal a fundamental trade-off between asymptotic exactness and local detection power.

We next exploit the marginal distributions to improve full-sample calibration. Though the coupling is unknown, the common marginal constrains the variance of the full-sample contrast. We show that the usual spectral covariance bound is attainable only when the feature distribution is symmetric about its mean, which, for a characteristic kernel, occurs only for an equal-mass two-point marginal. A Wasserstein identity characterizes the gap in the largest feasible variance trace, connecting our analysis to complete mixability \citep{WangWang2011Mixability,WangWang2016Mixability} and variance bounds under unidentified joint laws \citep{AronowGreenLee2014}. Combining this transport constraint with the marginal covariance spectrum yields a potentially smaller critical value while preserving asymptotic validity uniformly over couplings of each fixed marginal. 

To achieve asymptotic similarity, we investigate ordinary block studentization, regularized Block and directional Split tests. Unlike blocking for independent samples \citep{zaremba2014btestslowvariancekernel}, randomly formed blocks may share original subjects, creating dependence that must be accounted for. We establish uniform normal approximations and show that these procedures detect local alternatives at kernel mean distance \(B^{1/4}/\sqrt N\), where \(B\) is the number of blocks. This slower rate illustrates the detection cost of these constructions, although its optimality among all asymptotically similar tests remains open. Averaging over block orderings instead recovers a full-sample contrast with coupling-dependent calibration.

The experiments compare two cutoffs for the same full-sample statistic
and examine the effect of recalibration on full-sample and block tests.
The glucose application bounds how many participants crossed each of two
thresholds from the lists alone. 

\section{Observation model and the calibration dilemma}\label{sec:setup}
\subsection{Unordered observations and the full-sample contrast}\label{sec:obs-model}
Let $(U_i, V_i)$, $i = 1, \dots, N$, be independent and identically distributed pairs on a standard Borel observation space $\mathcal{X}$, with joint law $\Gamma$ and marginal laws $P, Q$. Dependence within a pair is unrestricted, and $\mathcal{G}(P, Q)$ denotes the class of couplings with marginals $P, Q$. Only the two unordered multisets are observed. After relabelling the first list, an independently randomized ordering takes the form
\begin{equation}\label{eq:setup-observation-model}
X_i = U_i, \qquad Y_{\pi(i)} = V_i, \qquad i = 1, \dots, N,
\end{equation}
where $\pi$ is a uniform permutation of $\{1, \dots, N\}$ independent of $(U_i, V_i)_{i=1}^N$. We test $H_0: P = Q$ against $H_1: P \ne Q$.

For the full-sample calibration, let $\phi: \mathcal{X} \to \mathcal{H}$ be a strongly measurable feature map into a separable Hilbert space $\mathcal{H}$, fixed prior to examining the test data, with $0 < D_{\mathrm{diam}} = \sup_{x,y}\|\phi(x) - \phi(y)\| < \infty$ (if $D_{\mathrm{diam}} = 0$, the contrast vanishes and never rejects). Write $\mu_P = \mathbb{E}_P\phi(X)$, $\mu_Q = \mathbb{E}_Q\phi(Y)$, and $\Delta = \|\mu_P - \mu_Q\|$, and define the order-invariant full-sample statistic
\begin{equation}\label{eq:full-statistic}
T_N = N\|\hat{\mu}_X - \hat{\mu}_Y\|^2,
\qquad
\hat{\mu}_X = N^{-1}\sum_{i=1}^N \phi(X_i),
\qquad
\hat{\mu}_Y = N^{-1}\sum_{i=1}^N \phi(Y_i).
\end{equation}
Section~\ref{sec:blocking} also allows unbounded distance kernels under its stated moment assumptions. Although individual latent differences $\phi(U_i) - \phi(V_i)$ are unobservable, their sum equals $N(\hat{\mu}_X - \hat{\mu}_Y)$ identically. Under $H_0$, the Hilbert-space central limit theorem implies $T_N$ converges in distribution to $\|G_\Gamma\|^2$, where $G_\Gamma \sim \mathcal{N}_{\mathcal{H}}(0, A_\Gamma)$, where $A_\Gamma = \operatorname{cov}_\Gamma\{\phi(U) - \phi(V)\}$ depends on the unknown coupling $\Gamma$. 

\subsection{Independence cutoffs and coupling estimation}\label{sec:dilemma}
{Let \((U,V)\) be an original pair with marginals \(P\) and \(Q\).
Draw \(U'\sim P\) and \(\tilde V,V'\sim Q\) independently of one another and of \((U,V)\). With Euclidean distance
\(d(x,y)=\|x-y\|\), the energy discrepancy
\citep{szekely2013} is
\(D^2(P,Q) =2\mathbb E \{d(U,\tilde V)\}-\mathbb E \{d(U,U') \}-\mathbb E \{d(V,V')\}.\)
Replacing \(P\) and \(Q\) by the empirical distributions
\(\hat P_X\) and \(\hat P_Y\) of the two lists gives the
\(V\)-statistic \(\hat D_V^2=D^2(\hat P_X,\hat P_Y)\).}
The usual off-diagonal contrast is
\begin{equation}\label{eq:hidden-energy}
 \hat D^2=\frac{1}{N(N-1)}\sum_{i\ne j}
 \{2d(X_i,Y_j)-d(X_i,X_j)-d(Y_i,Y_j)\}.
\end{equation}
The binary model below addresses two questions. How does dependence within pairs affect the null rejection probability? Can that dependence be estimated from the two lists when the links are unknown? We give the proofs in Section~S1 of the Supplement.

\begin{example}[Binary model]\label{ex:binary}
Fix $0 < r_0 < 1$, $\Theta = [-r_0, r_0]$, $\vartheta \in \Theta$, and $|t| < 1 - r_0$, and set
\begin{equation}\label{eq:alphabet-coupling}
\Gamma_{\vartheta,t}\{(u, v)\} = \frac{1 + \vartheta uv + (t/2)(u - v)}{4},
\qquad u, v \in \{-1, 1\}.
\end{equation}
The marginal means are $t/2$ and $-t/2$ with $\mathbb{E}(UV) = \vartheta$; at $t = 0$, both marginals are uniform and $\vartheta = \operatorname{cov}(U, V)$. With $\phi(u) = u/\sqrt{2}$, $T_N$ in \eqref{eq:full-statistic} equals $(N/2)(\bar{X} - \bar{Y})^2 = (N/2)\hat{D}_V^2$.
\end{example}

\begin{proposition}[Hidden-pair bias and binary size distortion]\label{prop:binary-ed}\label{lemma:deltamu}\label{prop:binary-ed-calibration}
Under \eqref{eq:setup-observation-model} on $\mathbb{R}^{d_{\rm obs}}$ with finite marginal first moments, $\mathbb{E}(\hat{D}^2)= D^2(P, Q) + 2[\mathbb{E}\{d(U, V)\} - \mathbb{E}\{ d(U, \tilde V) \}]/N$. In Example~\ref{ex:binary} at $t = 0$, $(N/2)\hat{D}_V^2$ converges to $(1 - \vartheta)\chi_1^2$ in distribution and $(N/2)\hat{D}^2$ converges to $(1 - \vartheta)\chi_1^2 - 1$ in distribution, so applying the $\alpha$-level independence cutoffs $q_{1-\alpha}(\chi_1^2) = F_{\chi_1^2}^{-1}(1-\alpha)$ and $q_{1-\alpha}(\chi_1^2) - 1$ yields limiting rejection probability $1 - F_{\chi_1^2}\{q_{1-\alpha}(\chi_1^2)/(1 - \vartheta)\}$, which is strictly below $\alpha$ for $\vartheta > 0$ and strictly above $\alpha$ for $\vartheta < 0$.
\end{proposition}

In Example~\ref{ex:binary} at $t = 0$, the unordered lists reduce to the positive-count vector $K_N = (K_{U,N}, K_{V,N})^\top$. Although $\operatorname{cov}_\vartheta(K_{U,N}, K_{V,N}) = N\vartheta/4$ identifies $\vartheta$ at any fixed $N$, Proposition~\ref{prop:alphabet-impossibility} shows that no estimator based on a single growing cohort is consistent at two distinct values of \(\vartheta\). The hidden coupling governs how the two counts fluctuate together across repeated cohorts.

\begin{proposition}[Mutual contiguity and estimation limit]\label{prop:alphabet-impossibility}
Let $\text{pr}_{\vartheta,N}$ denote the law of $K_N$ in Example~\ref{ex:binary} at $t = 0$. For any distinct $\vartheta_0, \vartheta_1 \in \Theta$, $(\text{pr}_{\vartheta_0,N})_{N \ge 1}$ and $(\text{pr}_{\vartheta_1,N})_{N \ge 1}$ are mutually contiguous, and for every estimator $\hat{\vartheta}_N$ (allowing parameter-independent randomization) and $0 < e < |\vartheta_1 - \vartheta_0|/2$,
\[
\liminf_{N \to \infty} \max_{j \in \{0, 1\}} \text{pr}_{\vartheta_j,N}\bigl\{|\hat{\vartheta}_N - \vartheta_j| \ge e\bigr\} > 0.
\]
\end{proposition}

Propositions~\ref{prop:binary-ed} and~\ref{prop:alphabet-impossibility} motivate calibrating $T_N$ uniformly across all couplings compatible with the observable marginal law rather than plugging in an estimated coupling.

\section{Calibration using marginal constraints}\label{sec:full-kernel}

\subsection{Feasible covariance and the spectral envelope}
\label{subsec:full-spectral-envelope}
Under \(P=Q\), let \(\Sigma\) be the marginal feature covariance and
\(A_\Gamma=\operatorname{cov}_\Gamma\{\phi(U)-\phi(V)\}\).
For every hidden coupling,
\begin{equation}\label{eq:full-cov-trace}
 0\preceq A_\Gamma\preceq4\Sigma,\qquad
 \operatorname{tr}(A_\Gamma)\le\tau(P),\qquad
 \tau(P)=\sup_{\Pi\in\mathcal G(P,P)}
       \int\|\phi(x)-\phi(y)\|^2\,d\Pi(x,y),
\end{equation}
where \(\tau(P)\) is the transport budget. Equation \eqref{eq:full-cov-trace} shows that the trace is a linear transport optimum, not a Gaussian-quantile optimum, as the latter depends on the whole covariance spectrum.

For \(G_\Gamma\sim\mathcal N_{\mathcal H}(0,A_\Gamma)\), let
\(q_{1-\alpha}\) denote the \((1-\alpha)\)-quantile. Let
\(b_j=4\lambda_j(\Sigma)\), in decreasing order, and
\(Q_b=\sum_j b_jZ_j^2\), where the \(Z_j\) are independent standard
normals. Write
\[
 c^*(P)=\sup_{\Gamma\in\mathcal G(P,P)}
 q_{1-\alpha}(\|G_\Gamma\|^2),\qquad
 c_E(P)=q_{1-\alpha}(Q_b).
\]

Pairing each centred feature vector \(z\) with \(-z\) would give
covariance \(4\Sigma\). The standard Borel assumption lets us realize
any feature coupling by an observation coupling. Let
\(F=\mathcal L\{\phi(X)\}\), \(F^-=\mathcal L\{2\mu_P-\phi(X)\}\),
and let \(W_2\) be quadratic Wasserstein distance.

\begin{theorem}[Attainability and marginal geometry]
\label{thm:reflection-gap}
For \(\Sigma\ne0\),
\begin{equation}\label{eq:reflection-gap}
 4\operatorname{tr}\Sigma-\tau(P)=W_2^2(F,F^-).
\end{equation}
The following are equivalent: \(F=F^-\); some admissible coupling has
\(A_\Gamma=4\Sigma\); and \(c^*(P)=c_E(P)\) at any specified
\(0<\alpha<1\). If \(F\ne F^-\), then
\(c^*(P)<c_E(P)\) at every such level.
If the kernel is characteristic on the observation space, equality
occurs only when
\(P=(\delta_x+\delta_y)/2\) for two distinct points \(x,y\).
\end{theorem}


The symmetry condition requires \(\phi(X)\) to have the same distribution as \(2\mu_P-\phi(X)\). A nonlinear feature map can
turn a symmetric scalar law into an asymmetric feature law.
When reflection pairing is feasible, the two feature vectors sum
to \(2\mu_P\), as in complete mixability
\citep{WangWang2011Mixability,WangWang2016Mixability}.
The identity measures the gap between the spectral trace
bound and the largest trace attainable over all couplings. This
identity, together with related scalar variance bounds
\citep{AronowGreenLee2014}, motivates the transport refinement below.

\subsection{Transport refinement of the Gaussian reference}
\label{subsec:full-transport-refinement}

Write \(\tau=\tau(P)\). Fill these spectral bounds only up to the transport budget:
\begin{equation}\label{eq:full-fill}
  g_j=\min\{b_j,(\tau-\sum_{i<j}b_i)_+\}.
\end{equation}

Using the same standard normal draws \(Z_j\) as in \(Q_b\), form
\begin{equation}\label{eq:full-hybrid}
  Q_g=\sum_jg_jZ_j^2,\qquad
  H=\min\{Q_b,\max(2\tau,Q_g)\}.
\end{equation}
The Gaussian quadratic-form comparison gives the required
upper-tail bound for \(Q_g\) at thresholds \(c>2\tau\) \citep[Theorem~1 and Corollary~3]{RoostaSzekely2015}. 
The definition of \(H\) therefore combines the transport bound from $Q_g$ with the spectral bound $Q_b$, which holds at every threshold. With the same normal draws in both sums, Supplement Section~S2.2 shows \(Q_g\le Q_b\).

\begin{theorem}[A transport refinement of the spectral envelope]
\label{thm:full-transport}
Suppose \(\Sigma\ne0\). For every coupling with common marginal \(P\),
\(G_\Gamma\sim\mathcal N_{\mathcal H}(0,A_\Gamma)\) satisfies
\[
 \text{pr}(\|G_\Gamma\|^2>c)\le\text{pr}(H>c),\qquad c\in\mathbb R.
\]
Writing \(q_{1-\alpha}\) for a quantile, the resulting critical values obey
\begin{equation}\label{eq:full-critical-sandwich}
 c^*(P)\le c_T(P)
 =\min[ q_{1-\alpha}(Q_b), \max\{2\tau,q_{1-\alpha}(Q_g)\}]
 \le c_E(P)=q_{1-\alpha}(Q_b).
\end{equation}

If \(\tau<4\operatorname{tr}\Sigma\) and \(2\tau<c_E(P)\),
then \(c_T(P)<c_E(P)\).
\end{theorem}


How much of the excess \(c_E-c^*\) can the transport rule remove? Let \(P\) be uniform on three categories with indicator kernel. At level \(0.05\), pairing each
category with the next in a three-cycle attains the largest Gaussian quantile over all couplings, giving \(c^*=-2\log(0.05)\). The transport budget is \(\tau=2\), and the filled weights are \((4/3,2/3)\). The three cutoffs are
 \[
 (c^*,c_T,c_E)=(5.9915,\,6.1710,\,7.9886).
 \]
 The transport rule therefore removes \(91.0\%\) of the excess in the spectral cutoff, as measured by \((c_E-c_T)/(c_E-c^*) \approx 0.910\). See Supplement Section~S2.11. If \(c_E\le 2\tau\), then \(c_T=c_E\). The 100-point example in Supplement Section~S2.10 gives \(c^*<c_E = c_T\). Therefore, the transport rule can return the spectral cutoff even when a lower cutoff is possible.

\subsection{The executable procedure and its guarantee}
\label{subsec:full-procedure}
 Estimate \(P\) by pooled empirical marginal
\(\hat R=(2N)^{-1}\sum_i(\delta_{X_i}+\delta_{Y_i})\),
 and compute its feature covariance \(\hat\Sigma\).
 A feasible dual solution gives a certified upper bound \(\tau_U\) on the empirical transport budget. For calibration, use \(
\hat\tau =\min\{\tau_U,\,4\operatorname{tr}(\hat\Sigma),\,D_{\mathrm{diam}}^2\}\ge \tau(\hat R).
\) For the same Gaussian draws, monotonicity in the budget makes
the cutoff at \(\hat\tau\) at least as large as that at
\(\tau(\hat R)\).
For consistency of the empirical optimum and covariance, see Supplement Section~S2.3.

Using Gaussian random numbers independent of the data, generate
\(L\) conditionally independent copies of \(H\) in
\eqref{eq:full-hybrid} with the estimated spectrum and capped budget
\(\hat\tau\). Reject when
\begin{equation}\label{eq:full-mc-test}
  T_N>\hat H_{(k_L)},\qquad
  k_L=\lceil(1-\alpha)(L+1)\rceil\le L.
\end{equation}
Write \(r_L=(L+1-k_L)/(L+1)\).
The same reference draws give the spectral comparator
\(T_N>\hat Q_{b,(k_L)}\). Since each \(\hat H\le\hat Q_b\),
every spectral rejection \(T_N>\hat Q_{b,(k_L)}\) is also a transport rejection.

\begin{theorem}[Coupling-uniform asymptotic validity]
\label{thm:full-plugin}
Fix a common marginal \(P\) with bounded feature diameter and
nonzero feature covariance, and fix \(L\) as in \eqref{eq:full-mc-test}.
For any feasible dual certificate, the test using the capped
empirical budget \(\hat\tau\) defined above satisfies 
\[
  \limsup_{N\to\infty}\sup_{\Gamma\in\mathcal G(P,P)}
  \text{pr}_{\Gamma,\mathrm{ref}}\{T_N>\hat H_{(k_L)}\}
  \le r_L\le\alpha.
\]
The rule is consistent for fixed alternatives with \(\Delta>0\).
The same conclusions hold for the spectral comparator.
\end{theorem}

%
Under the null, the limiting statistic exceeds the cutoff no
more often than one extra independent reference draw. With ties
broken at random, the extra draw is equally likely to occupy
each of the \(L+1\) ranks. Only ranks above \(k_L\) can exceed
the cutoff, giving the bound \(r_L\) for fixed \(L\)
and all couplings of each fixed common marginal (Supplement
Section~S2.4). The test in
Theorem~\ref{thm:full-finite} gives the finite-sample benchmark.

For an empirical support of size \(s\), with weights \(p_i\) and costs
\(C^{\rm exact}_{ij}=\|\phi(z_i)-\phi(z_j)\|^2\), the symmetric transport dual is
\begin{equation}\label{eq:full-dual}
  \min_{\theta\in\mathbb R^s}2\sum_i p_i \theta_i
  \quad\text{subject to}\quad \theta_i+\theta_j\ge C^{\rm exact}_{ij}\quad(1\le i,j\le s).
\end{equation}

We make the dual vector feasible by adding to each \(\theta_i\)
half the largest violation in row \(i\), with zero adjustment
if the row is feasible. For stored costs, we round down and
up on a dyadic grid and check the bounds using exact integer
arithmetic. For exact squared feature distances, we first
enclose each cost in an interval. A feasible plan evaluated
at the lower endpoints gives a lower bound, and a feasible
dual vector checked at the upper endpoints gives an upper
bound. With \(s\) support points, the dual check requires
\(s(s+1)/2\) inequalities. See Supplement
Section~S2.6.

\subsection{A complementary calibration under spectral spread}
\label{subsec:diffuse-certificate}

The floor \(2\tau\) in the hybrid reference (\ref{eq:full-hybrid}) can be costly when variance is spread over many directions. A complementary bound makes this limitation and a tractable regime explicit. For the filled spectrum in (\ref{eq:full-fill}), put
\(v_g=\sum_j g_j^2\), \(r_g=g_1\), and
\(t_\alpha=\log(1/\alpha)\). Define
\begin{align}
  c_-(P)&=\max\{0,\tau-\sqrt{2v_g\alpha/(1-\alpha)}\},\notag\\
  c_+(P)&=\tau+2\sqrt{v_gt_\alpha}+2r_gt_\alpha.
  \label{eq:diffuse-bracket}
\end{align}

\begin{theorem}[A quantitative bracket and its relative width]
\label{thm:diffuse-bracket}
For any \(0<\alpha<1\), \(c_-(P)\le c^*(P)\le c_+(P)\).
If a sequence of feature laws has \(\tau>0\) and
\({r_g}/{\tau} \to0\), then at fixed \(\alpha\),
\[
  c_-(P)/\tau\to1,\qquad c^*(P)/\tau\to1,
  \qquad c_+(P)/\tau\to1.
\]
Whenever \(\tau>0\), the width is bounded by
\begin{equation}\label{eq:diffuse-width}
  \frac{c_+-c_-}{\tau}
  \le \sqrt{\frac{2v_g\alpha}{\tau^2(1-\alpha)}}
      +2\sqrt{\frac{v_gt_\alpha}{\tau^2}}
      +\frac{2r_gt_\alpha}{\tau}.
\end{equation}
More generally, a feasible primal value \(\tau_L\le\tau\) and a dual
upper bound \(\tau\le\tau_U\le\sum_j b_j\) give a bracket by using
the fill at \(\tau_U\), replacing the leading \(\tau\) in the lower
endpoint by \(\tau_L\), and the leading \(\tau\) in the upper endpoint
by \(\tau_U\).
\end{theorem}


The upper endpoint uses the Gaussian bound of
\citet{HsuKakadeZhang2012}, and the lower endpoint uses a feasible
coupling. At fixed \(\alpha\), the relative width of the cutoff
bracket tends to zero if \((r_U+\tau_U-\tau_L)/\tau\to0\),
where \(r_U\) is the largest weight in the fill at \(\tau_U\).
A large support can still have concentrated weights. These bounds
concern population Gaussian cutoffs. A uniform Gaussian approximation for the sample statistic as the support grows requires a separate argument.


The analytic rule computes its cutoff \(\hat c_+\) using the same capped dual budget. The continuity and monotonicity arguments for Theorem~\ref{thm:full-plugin} give asymptotic size control uniformly over all couplings of each fixed common marginal. Our experiments use \eqref{eq:full-mc-test}. Taking the unadjusted minimum of its random cutoff and \(\hat c_+\) is not justified.

For an explicit boundary case, let \(P\) be uniform on an even number
 \(s\) of categories and use the indicator kernel.
 Then \(\tau=2\), \(b_j=4/s\) for \(j\le s-1\), and the fill has
 \(s/2\) nonzero coordinates equal to \(4/s\). Consequently
 \(c^*\to2\) and \(c_+\to2\), whereas \(c_E\to4\) and
 \(c_T\to4\). A coupling that pairs categories in disjoint transpositions
 has Gaussian quantile \((4/s)q_{1-\alpha}(\chi^2_{s/2})\), which is a
 feasible lower bound for \(c^*\). Thus the hybrid rule can remain loose even when the analytic bracket is relatively tight. Supplement Table~S1 gives deterministic numerical evaluations.

\section{Uniform validity and the cost of asymptotic similarity}\label{sec:benchmarks}

We distinguish validity, which bounds the null rejection probability, from
asymptotic similarity, which requires it to converge to the nominal level.

\subsection{A finite-sample benchmark and the $N^{-1/2}$ minimax rate}\label{sec:minimax-rate}
The bounded-differences inequality gives a full-sample test that controls size at every sample size. Together with a two-point lower bound, it establishes the minimax separation rate \(N^{-1/2}\) in kernel mean distance \(\Delta=\|\mu_P-\mu_Q\|\). For related constructions with independent samples, see \citet{G2012AKernel}.


\begin{theorem}[Full-sample validity and a matching rate]\label{thm:full-finite}
Fix $0 < \alpha, \beta < 1$ and $D_{\mathrm{diam}} > 0$. For every law of independent and identically distributed pairs with feature diameter at most $D_{\mathrm{diam}}$, the rule
\[
T_N > D_{\mathrm{diam}}^2\bigl\{1 + \sqrt{2\log(1/\alpha)}\bigr\}^2
\]
has finite-sample level at most $\alpha$ when $P = Q$. Its power is at least $1 - \beta$ whenever
\[
\sqrt{N}\Delta \ge D_{\mathrm{diam}}\bigl\{2 + \sqrt{2\log(1/\alpha)} + \sqrt{2\log(1/\beta)}\bigr\}.
\]
If the feature map is nonconstant, fix two points at feature distance $d > 0$. Any level-$\alpha$ test over the same class has power at most $\alpha + \sqrt{N}\Delta/d$ on an independent-arm two-point submodel with $0 \le \Delta \le d$. Thus, for any fixed target power \(1-\beta>\alpha\), the minimax separation rate in kernel mean distance is \(N^{-1/2}\).
\end{theorem}

The guarantee is uniform over marginals and couplings in the bounded-feature
class, without a Gaussian approximation. For a characteristic kernel,
\(\Delta=0\) is equivalent to \(P=Q\)
\citep{Sriperumbudur2010,SriperumbudurFukumizuLanckriet2011}.
Transport sharpens the cutoff under an asymptotic guarantee.

\subsection{Two-directional local power under asymptotic exactness}\label{sec:exactness-barrier}
For similarity, consider first an alphabet of $K \ge 2$ categories with reference marginal $p = (p_1, \dots, p_K)^\top$ satisfying $p_u > 0$ for all $u$. Put $d = K - 1$, $q = (p_1, \dots, p_d)^\top$, and $\Sigma_p = \operatorname{diag}(q) - qq^\top$. For any symmetric $d \times d$ matrix $C$, define
\[
L(C)=
\begin{pmatrix}
C & -C1_d\\
-1_d^\top C & 1_d^\top C1_d
\end{pmatrix},
\qquad
\mathcal C_p
=\bigl\{C=C^\top:pp^\top+L(C)>0\ \text{entrywise}\bigr\},
\]
where ${1}_d$ is the $d$-vector of ones. Because the row and column sums of $L(C)$ vanish, $pp^\top + L(C)$ ranges over symmetric joint tables with common margin $p$ and indicator cross-covariance $C_{uv} = \operatorname{cov}\{{1}(U_i = u), {1}(V_i = v)\}$ ($1 \le u,v \le d$). For a common local drift $a \in \mathbb{R}^d$ and marginal contrast $h \in \mathbb{R}^d$, write $\tilde a = (a_1, \dots, a_d, -\sum_{j=1}^d a_j)^\top$, define $\tilde h$ analogously, and set
\begin{equation}\label{eq:main-finite-alphabet-table}
p_N^\pm = p + N^{-1/2}(\tilde a \pm \tilde h/2),
\qquad
J_{N,a,h,C} = p_N^+(p_N^-)^\top + L(C).
\end{equation}
On compact parameter sets, the tables are uniformly positive for large $N$. At $h=0$ the margins coincide; replacing $h$ by $-h$ exchanges them. Let $\beta_N(a, h, C)$ be the rejection probability of any test based on the unordered samples, allowing parameter-independent auxiliary randomization.
\begin{theorem}[Opposite-shift power barrier under asymptotic exactness]\label{thm:main-finite-alphabet}
In model \eqref{eq:main-finite-alphabet-table}, suppose that $\beta_N(a, 0, C) \to \alpha$ at every point of $\mathcal{A}_0 \times \mathcal{C}_0$, where $\mathcal{A}_0 \subset \mathbb{R}^d$ is nonempty and open and $\mathcal{C}_0 \subset \mathcal{C}_p$ is nonempty and open in the space of symmetric matrices. Then
\begin{equation}\label{eq:main-fa-opposite}
\frac{\beta_N(a, h, C) + \beta_N(a, -h, C)}{2} \longrightarrow \alpha
\end{equation}
uniformly on compact subsets of $\mathbb{R}^d \times \mathbb{R}^d \times \mathcal{C}_p$.
\end{theorem}

If a procedure's rejection probability is invariant under exchanging the two samples, then $\beta_N(a, h, C) = \beta_N(a, -h, C)$ and Theorem~\ref{thm:main-finite-alphabet} forces $\beta_N(a, h, C) \to \alpha$ in every direction at the $N^{-1/2}$ scale. A parameter-independent Markov emission kernel transfers this obstruction directly to smooth continuous distributions on $\mathbb{R}^{d_{\rm obs}}$.

\begin{proposition}[Transfer to smooth observation spaces]\label{prop:smooth-transfer}
Let \(f_0\) be a strictly positive smooth density on
\(\mathbb R^{d_{\rm obs}}\). Choose smooth, nonnegative, linearly
independent functions \(\omega_1,\ldots,\omega_K\) summing to one.
Set \(p_u=\int\omega_u f_0>0\) and \(f_u=\omega_u f_0/p_u\).
Given a category pair \((u,v)\) in \eqref{eq:main-finite-alphabet-table}, draw the two observations independently with densities \(f_u\) and \(f_v\), yielding the joint density 
\begin{equation}\label{eq:smooth-emission}
\gamma_{N,a,h,C}(x, y) = \sum_{u,v=1}^K J_{N,a,h,C}(u, v)\,f_u(x)f_v(y),
\qquad x, y \in \mathbb{R}^{d_{\rm obs}}.
\end{equation}
For any test based on the two unordered continuous samples, asymptotic exactness on $\mathcal{A}_0 \times \mathcal{C}_0$ implies \eqref{eq:main-fa-opposite} uniformly on compact subsets of $\mathbb{R}^d \times \mathbb{R}^d \times \mathcal{C}_p$, while fixed $h \ne 0$ produces marginal densities at $L_1$ distance of order $N^{-1/2}$ that remain smooth and strictly positive for large $N$.
\end{proposition}

The proof compares the histogram experiment in total variation,
uniformly on compact parameter sets, with independent Gaussian vectors
\(S\sim N_d\{a,(\Sigma_p+C)/2\}\) and \(D\sim N_d\{h,2(\Sigma_p-C)\}\).
Gaussian location completeness for \(S\) and precision variation for
\(D\) force the even part of an exactly similar test to equal \(\alpha\)
\citep{LehmannScheffe1950}. Compactness transfers the restriction to arbitrary test sequences. The theorem leaves open how much larger than \(N^{-1/2}\) a shift must be to achieve power above \(\alpha\) in both directions under asymptotic similarity.

\subsection{The boundary depends on covariance structure}
The open-set condition is substantive. The following criterion identifies
which covariance restrictions retain local information. A randomized
Gaussian test is represented by a measurable function
\(\varphi:\mathbb R^{2d}\to[0,1]\).

\begin{proposition}[A criterion for affine families of precisions]
\label{prop:fa-precision}
Consider independent \(S\sim N_d(a,A_\eta)\) and
\(D\sim N_d(h,Q_\eta^{-1})\), where \(A_\eta\) is positive
definite and
\(Q_\eta=Q_0+\sum_{j=1}^r\eta_j H_j\) is positive definite for
\(\eta\) in an open neighbourhood of zero. Each \(H_j\) is symmetric.
Define \(T(D)=(D^\top H_j D)_{j=1}^r\), and let \(\mathbb E_0\)
denote expectation for \(D\sim N_d(0,Q_0^{-1})\). Put
\(\varphi_{\text{even}}(s,z)=\{\varphi(s,z)+\varphi(s,-z)\}/2\).
For a nonempty open set of \(a\)'s, exact null rejection probability
\(\alpha\) for every \(a,\eta\) is equivalent to
\begin{align}
\label{eq:fa-condition}
 \mathbb E_0\{\varphi_{\text{even}}(s,D)\mid T(D)\}=\alpha
 \quad\text{almost surely for Lebesgue-almost every }s .
\end{align}
Every such test has average power \(\alpha\) against every pair
of shifts \(h,-h\) if and only if \(DD^\top\) is measurable with
respect to \(T(D)\), modulo null sets under the reference law.
\end{proposition}




Proposition~\ref{prop:fa-precision} distinguishes precision families according to whether \(T(D)\) determines \(DD^\top\) almost surely. The number of nuisance parameters alone does not describe the power restrictions. Supplement Example~S1 illustrates this.

\begin{example}[A restricted coupling family with retained local power] \label{ex:main-finite-alphabet-scale}
Let $K=3, p=(1,1,1)^\top/3$, and restrict the local model
to \(C=\rho\Sigma_p\), with \(-1/4\le\rho\le1/2\).
The baseline table is
\((1-\rho)pp^\top+\rho\operatorname{diag}(p)\), which is strictly
positive and has the equal-input form described by \citet{Baake2022}.
The whitened contrast satisfies
\(W=\Sigma_p^{-1/2}D\sim N_2\{\Sigma_p^{-1/2}h,2(1-\rho)I_2\}\).
For a fixed unit vector \(e_0\), the rule
\[
 |e_0^\top W|/\|W\|>\cos(\pi\alpha/2)
\]
has null probability \(\alpha\) for any \(\rho\), since
the null direction is uniform \citep{WangGelfand2013}.
Its power is strictly greater than \(\alpha\) at both
\(h=\pm\mu\Sigma_p^{1/2}e_0\) for any \(\mu>0\).
Using the pooled empirical marginal for whitening gives the
corresponding asymptotically similar categorical test.
\end{example}


Supplement Lemma~S3 gives the results for tests with exact size at a fixed sample size. In the restricted covariance family, the example shows a test can gain power in some directions. The smooth construction shows that the same power restriction can arise in some continuous models.

\section{Studentized blocking and its detection cost}\label{sec:blocking}

Blocking gives a constructive route to asymptotic similarity.

\subsection{Block and Split statistics}\label{sec:block-constructions}
After applying the independent uniform ordering in \eqref{eq:setup-observation-model}, partition $[N]$ into $B \ge 2$ contiguous blocks $\mathcal{I}_1, \dots, \mathcal{I}_B$ of sizes $m_b = |\mathcal{I}_b| \in \{m, m+1\}$, where $\bar{m} = N/B$, $m = \lfloor \bar{m} \rfloor$, and the first $N - Bm$ blocks have size $m + 1$.

For a measurable symmetric positive-definite characteristic kernel $k$ on $\mathcal{X}$ with feature map $\phi_k$ in a separable reproducing kernel Hilbert space $\mathcal{H}_k$ satisfying $\int \sqrt{k(x, x)}\,dR(x) < \infty$ ($R \in \{P, Q\}$), write $\Delta_k(P, Q) = \|\mu_k(P) - \mu_k(Q)\|_{\mathcal{H}_k}^2$ (which equals $\Delta^2$ in Section~\ref{sec:setup} when $\phi = \phi_k$). With $W_i = (X_i, Y_i)$ and $m_b \ge 2$, define the within-block contrasts \citep{zaremba2014btestslowvariancekernel}, their mean, and their sample variance by
\[
h_k(W_i, W_j) = k(X_i, X_j) + k(Y_i, Y_j) - k(X_i, Y_j) - k(X_j, Y_i),
\]
\[
D_{b,k} = \frac{1}{m_b(m_b - 1)}\sum_{i \ne j \in \mathcal{I}_b} h_k(W_i, W_j),
\]
\[
M_k = \frac{1}{B}\sum_{b=1}^B D_{b,k},
\qquad
\overline{D^2}_k = \frac{1}{B}\sum_{b=1}^B D_{b,k}^2,
\qquad
\hat{\sigma}_k^2 = \frac{1}{B - 1}\sum_{b=1}^B (D_{b,k} - M_k)^2.
\]
Ordinary block studentization (Block-SV) uses $U_{B,k}^{\mathrm{sv}} = \sqrt{B}M_k/\hat{\sigma}_k$ (defined as $\pm\infty$ according to the sign of $M_k$ if $\hat{\sigma}_k = 0$ and $M_k \ne 0$, and $0$ if $\hat{\sigma}_k = M_k = 0$), requiring only $O(Nm)$ kernel evaluations. For $\kappa^2 = 2 - B^2/N > 0$, the regularized Block statistic is
\begin{equation}\label{eq:method-Block-statistic}
U_B(k) = \kappa\frac{M_k}{\sqrt{\hat{V}_{B,k}}},
\qquad
\hat{V}_{B,k} = \frac{\bar{m} - B + 1}{N}\hat{\sigma}_k^2 + \frac{\bar{m} - 1}{N}\overline{D^2}_k,
\end{equation}
with $U_B(k) = 0$ if $\hat{V}_{B,k} \le 0$. Both Block-SV and Block reject when their score exceeds $z_{1-\alpha} = \Phi^{-1}(1-\alpha)$. Block-adj changes only that cutoff for Block in the sensitivity comparison of Supplement Section~S8.9. Writing $\lambda_B = (\bar{m}-1)/(N\kappa^2)$, the effective denominator satisfies
\[
\frac{\hat{V}_{B,k}}{\kappa^2} = (1 - \lambda_B)\frac{\hat{\sigma}_k^2}{B} + \lambda_B M_k^2,
\]
so for \(0<\lambda_B<1\) it regularizes small realizations of
\(\hat{\sigma}_k^2\) via \(M_k^2\) at the same \(O(Nm)\)
kernel evaluation cost. In this regime, \(U_B(k)\) is a strictly
increasing transformation of \(U_{B,k}^{\mathrm{sv}}\)
(Supplement Section~S8.8) and shares its leading null variance
scale (Supplement Section~S5). On Euclidean space $\mathcal{X} = \mathbb{R}^{d_{\rm obs}}$ with $d(x, y) = \|x - y\|$, the distance-induced kernel $k_d(x, y) = \frac{1}{2}\{d(x, x_0) + d(y, x_0) - d(x, y)\}$ satisfies $D^2(P, Q) = 2\Delta_{k_d}(P, Q)$ \citep{Sejdinovic2013,szekely2013} and yields an anchor-invariant energy Block test $U_B(k_d)$.

For Euclidean observations and $m_b \ge 4$, the Split test instead contrasts each block of one sample against the full opposite sample \citep{wang2022paired}:
\begin{equation}\label{eq:unequal-split-contrast}
\hat{D}_{X,b}^2 = \frac{2}{m_b N}\sum_{i \in \mathcal{I}_b}\sum_{j=1}^N d(X_i, Y_j)
  - \frac{1}{m_b(m_b - 1)}\sum_{i \ne j \in \mathcal{I}_b} d(X_i, X_j)
  - \frac{1}{N(N - 1)}\sum_{i \ne j} d(Y_i, Y_j),
\end{equation}
with $\hat{D}_{Y,b}^2$ defined by interchanging $X$ and $Y$. For a marginal sample of size $n_{\rm marg}$ with distance matrix $(d_{ij})$, row sums $d_{i+}$, and grand sum $d_{++}$, let $A_{ij} = d_{ij} - (d_{i+} + d_{j+})/(n_{\rm marg} - 2) + d_{++}/\{(n_{\rm marg} - 1)(n_{\rm marg} - 2)\}$ ($i \ne j$), $A_{ii} = 0$, and form the U-centred distance variance $\{n_{\rm marg}(n_{\rm marg} - 3)\}^{-1}\sum_{i \ne j} A_{ij}^2$ \citep[Proposition~1]{SzekelyRizzo2014}. Denoting these estimates within blocks by $s_{X,b}^2, s_{Y,b}^2$ and on full samples by $s_{\mathrm{full},X}^2, s_{\mathrm{full},Y}^2$, set $\hat{\sigma}_X^2 = B^{-1}\sum_{b=1}^B s_{X,b}^2 + s_{\mathrm{full},Y}^2$, $\hat{\sigma}_Y^2 = B^{-1}\sum_{b=1}^B s_{Y,b}^2 + s_{\mathrm{full},X}^2$, and
\begin{equation}\label{eq:split-stat}
C_{m,N} = \sum_{b=1}^B \frac{1}{m_b(m_b - 1)} + \frac{2}{N}\sum_{b=1}^B \frac{1}{m_b} + \frac{B^2}{N(N - 1)},
\qquad
U_s = \frac{U_X + U_Y}{\sqrt{2 + 8/B}},
\end{equation}
where $U_X = S_X/\sqrt{C_{m,N}\hat{\sigma}_X^2}$ with $S_X = \sum_{b=1}^B \hat{D}_{X,b}^2$, $U_Y = S_Y/\sqrt{C_{m,N}\hat{\sigma}_Y^2}$ with $S_Y = \sum_{b=1}^B \hat{D}_{Y,b}^2$ (setting $U_s = 0$ if $\hat{\sigma}_X^2 \le 0$ or $\hat{\sigma}_Y^2 \le 0$). The Split test rejects when \(U_s>z_{1-\alpha}\).

Averaging over all auxiliary orderings removes the block randomization:
\begin{proposition}[Averaging raw statistics over orderings]\label{prop:order-average}
Condition on the two observed lists $(X, Y)$. Averaging $M_k$ over independent uniform reorderings of each list with the partition $(\mathcal{I}_b)_{b=1}^B$ fixed gives
\[
\mathbb{E}_{\mathrm{ord}}(M_k \mid X, Y) = \frac{1}{N(N - 1)}\sum_{i \ne j}\bigl\{k(X_i, X_j) + k(Y_i, Y_j)\bigr\} - \frac{2}{N^2}\sum_{i,j=1}^N k(X_i, Y_j),
\]
while $\mathbb{E}_{\mathrm{ord}}(S_X/B \mid X, Y)$ and $\mathbb{E}_{\mathrm{ord}}(S_Y/B \mid X, Y)$ both equal the corresponding full-sample energy contrast. If \(\mathbb E M_1^2<\infty\), for \(R_{\rm ord}\) conditionally independent
orderings with raw scores \(M_1,\dots,M_{R_{\rm ord}}\), the variance satisfies $\operatorname{var}(R_{\rm ord}^{-1}\sum_{r=1}^{R_{\rm ord}} M_r) = \operatorname{var}\{\mathbb{E}(M_1 \mid X, Y)\} + R_{\rm ord}^{-1}\mathbb{E}\{\operatorname{var}(M_1 \mid X, Y)\}$.
\end{proposition}

The averaged contrast therefore returns to the coupling-dependent
full-sample problem. Finite aggregation of studentized scores also
requires a new calibration.

\subsection{Coupling-uniform normal calibration}\label{sec:block-calibration}
Conditional on the random permutations, original pairs remain independent. The two measurements from one subject can appear in different blocks, creating block-wise dependence.
A loop uses both measurements from one subject. Repeated edges reuse the same two subjects. Supplement Lemma~S4 bounds the number of loops and the number of pairs of repeated edges.

Fix a common null marginal $P$ and let $U, U', U_1, \dots, U_4$ denote independent draws from $P$.
For Block-SV and Block, assume $B \ge 2$, $m_b \ge 2$, and let $\tilde k_P$ denote $k$ centred in both arguments under $P$. Put \(w_{P,k}=\mathbb E\{\tilde k_P(U,U')^2\}\) and
\[
 L_{4,k}^4=\max\Big\{\mathbb E|k(U,U')|^4,
  \sup_{\Gamma\in\mathcal G(P,P)}\mathbb E_\Gamma|k(U,V)|^4\Big\},
 \qquad \Lambda_k=1+L_{4,k}^4/w_{P,k}^2.
\]
Assume \(0<w_{P,k}<\infty\) and \(L_{4,k}<\infty\), as for bounded
nondegenerate characteristic kernels. Regularized Block additionally
requires \(\kappa^2\ge\epsilon>0\).
For Split, assume $B \ge 2$, $m_b \ge 4$, $\mathbb{E}\|U\| < \infty$. Let $a_P$ denote $d$ centred in both arguments under $P$, and put $v_P = \mathbb{E}\{a_P(U, U')^2\}$. Let $\Psi$ be the symmetrization over all $24$ permutations of $d_{12}^2 - 2d_{12}d_{13} + d_{12}d_{34}$ with $d_{ij} = d(U_i, U_j)$, and define $\beta_{4,P} = \mathbb{E}|a_P(U, U')|^4/v_P^2$, $\eta_{2,P} = \sup_{\Gamma\in\mathcal G(P,P)} \mathbb{E}_\Gamma\{a_P(U, V)^2\}/v_P$, $\zeta_P = \mathbb{E}\{\Psi(U_1, \dots, U_4)^2\}/v_P^2$, and $\mathcal{K}_P = 1 + \beta_{4,P} + \eta_{2,P} + \zeta_P$; assume $0 < v_P < \infty$ and $\mathcal{K}_P < \infty$ (for which $\mathbb{E}\|U\|^4 < \infty$ suffices when $v_P > 0$).

\begin{theorem}[Coupling-uniform normal calibration]\label{thm:main-uniform-size}
For a statistic $T$, define $$\mathcal{E}_N(T) = \sup_{\Gamma\in\mathcal G(P,P)}\sup_{z \in \mathbb{R}}|\text{pr}_{\Gamma,\pi}(T \le z) - \Phi(z)|.$$ Under the respective null assumptions above, there exists a numerical constant $C < \infty$ such that
\begin{equation}\label{eq:main-size}
\begin{gathered}
\mathcal{E}_N(U_s) \le \min\bigl\{1,\, C\mathcal{K}_P(B^{-1/3} + N^{-1/4})\bigr\}, \qquad
\mathcal{E}_N(U_{B,k}^{\mathrm{sv}}) \le \min\bigl\{1,\, C\Lambda_k B^{-1/3}\bigr\}, \\
\mathcal{E}_N\{U_B(k)\} \le \min\bigl\{1,\, C(1 + \epsilon^{-2})\Lambda_k B^{-1/3}\bigr\}.
\end{gathered}
\end{equation}
Consequently, each test satisfies $\sup_{\Gamma\in\mathcal G(P,P)}|\text{pr}_{\Gamma,\pi}(T > z_{1-\alpha}) - \alpha| \le \mathcal{E}_N(T)$.
\end{theorem}

\begin{table}[htbp]
\caption{Sufficient orders of the contributions to the Kolmogorov
normal-approximation bounds in Theorem~\ref{thm:main-uniform-size},
under fixed moment envelopes and $\kappa^2\ge\epsilon>0$ for Block.}
\label{tab:calib-decomp}
\begin{tabular}{@{}p{.6\linewidth}cc@{}}
\toprule
Contribution & Split & Block / Block-SV \\
\midrule
Numerator loop/diagonal bias
  & $B^{-1/2}$ & $B^{-1/2}$ \\
Canonical degenerate-sum central limit theorem
  & $B^{-1/2}+N^{-1/2}$ & $B^{-1/2}+N^{-1/2}$ \\
Studentization 
  & $N^{-1/4}+B^{-1}$ & $B^{-1/3}$ \\
Graph collisions and {numerator remainder smoothing}
  & $B^{-1} + B^{-1/3}$ & $B^{-1} + B^{-1/3}$ \\
\midrule
Overall bound
  & $B^{-1/3}+N^{-1/4}$ & $B^{-1/3}$ \\
\bottomrule
\end{tabular}
\end{table}

The proof applies D\"obler's direct Kolmogorov bound
\citep[Theorem~2.1]{Doebler2024} to canonical sums over original
subjects. Table~\ref{tab:calib-decomp} separates its contributions.
The choices \(B=\lfloor N^{1/3}\rfloor\) and
\(B=\lfloor\sqrt N\rfloor\) give size-error bounds
\(O(N^{-1/9})\) and \(O(N^{-1/6})\), respectively.

\subsection{Consistency and local Gaussian shifts}\label{sec:block-power}
On the finite alphabets of Theorem~\ref{thm:main-finite-alphabet}, the moment envelopes and positive null scales remain uniform under compact local common-marginal drifts. 
Under the stated block-growth conditions, the null rejection probabilities therefore converge to \(\alpha\) uniformly over these drifts and admissible couplings (Supplement Section~S4.6). We next determine the scale of shifts these tests can detect.

\begin{theorem}[Fixed alternatives and local Gaussian limits]\label{thm:main-general-local}
Assume $B, m \to \infty$, and for $U_B(k)$ assume $\kappa^2 \ge \epsilon > 0$.
\begin{enumerate}
\item[(i)] \emph{Fixed alternatives.} For Split, if $\mathbb{E}_P\|U\|^4 + \mathbb{E}_Q\|V\|^4 < \infty$, $v_P + v_Q > 0$, and $D^2(P, Q) > 0$, then
\[
\frac{U_s}{\sqrt{Nm}} \rightarrow \frac{\sqrt{2}\,D^2(P, Q)}{\sqrt{v_P + v_Q}} \quad \text{in probability}.
\]
For Block and Block-SV, if $\mathbb{E}_P k(U, U) + \mathbb{E}_Q k(V, V) < \infty$, $k$ has finite fourth moments under $P \otimes P$, $Q \otimes Q$, and $\Gamma$, and $\Delta_k(P, Q) > 0$, then
\[
\frac{U_B(k)}{\kappa\sqrt{N/(\bar{m} -1)}} \rightarrow 1 \quad \text{in probability}
\qquad\text{and}\qquad
\frac{U_{B,k}^{\mathrm{sv}}}{\sqrt{B}} \rightarrow +\infty \quad \text{in probability}.
\]
These limits hold uniformly for fixed marginals over couplings with common moment bounds.

\item[(ii)] \emph{Local alternatives.} Let $(P_t, Q_t)$ be a path with $P_0 = Q_0$ and $t_N \to 0$. Suppose the method-specific moment bounds in~(i) hold uniformly near $t = 0$, with $v_{P_0} > 0$ for Split and $w_{P_0,k} > 0$ for Block and Block-SV. Assume original pairs at $t$ and $0$ admit an independent and identically distributed joint construction across units under which the centred distinct-unit kernel interactions (using $k_d$ for Split and $k$ for Block) are $L_2$-continuous at $t = 0$. Define
\begin{equation}\label{eq:main-general-shifts}
\nu_{S,N} = \frac{\sqrt{Nm}\,D^2(P_{t_N}, Q_{t_N})}{\sqrt{v_{P_0}}},
\qquad
\nu_{B,N} = \frac{\sqrt{Nm}\,\Delta_k(P_{t_N}, Q_{t_N})}{\sqrt{8w_{P_0,k}}}.
\end{equation}
For $T_S = U_s$ and $T_B \in \{U_B(k), U_{B,k}^{\mathrm{sv}}\}$, whenever the corresponding shift $\nu_{A,N}$ is bounded,
\[
\sup_{z \in \mathbb{R}}\bigl|\text{pr}_{t_N}(T_A \le z) - \Phi(z - \nu_{A,N})\bigr| = o(1),
\qquad A \in \{S, B\},
\]
uniformly over path classes sharing a continuity modulus, moment envelopes, positive lower null-scale bounds, and bounded shifts.
\end{enumerate}
\end{theorem}

Theorem~\ref{thm:main-general-local} gives detection scales
\((Nm)^{-1/2}\asymp\sqrt B/N\) in squared discrepancy and
\(B^{1/4}/\sqrt N\) in kernel mean norm, matching independent
scaling for block tests based on maximum mean discrepancy \citep{ramdas2015tradeoffs}. On the binary path
\(t_N=hB^{1/4}/\sqrt N\), Split and Block have limiting powers
\(1-\Phi(z_{1-\alpha}-h^2)\) and
\(1-\Phi(z_{1-\alpha}-h^2/\sqrt8)\), respectively
(Supplement Proposition~S1).
At the root-\(N\) scale, the standardized shifts of these block tests
vanish. Under the assumptions of Theorem~\ref{thm:main-finite-alphabet},
the average power against opposite root-\(N\) shifts tends to \(\alpha\).
For exchange-invariant tests, the power in each direction therefore
tends to \(\alpha\). With the same distance-induced kernel, \(D^2=2\Delta_{k_d}\) and \(v_{P_0}=4w_{P_0,k_d}\) give
\(\nu_{S,N}=2\sqrt2\,\nu_{B,N}\). Split's larger local shift must be assessed alongside its finite-sample sensitivity to shared subjects.

\section{Detection gains under fixed marginal models}\label{sec:verify}

\subsection{Fixed alternatives and comparison protocol}

 Let \(P_{\rm obs},Q_{\rm obs}\) be the empirical glucose marginals from
 Section~\ref{sec:nhanes-ogtt-ordering}. Let \(R=(P_{\rm obs}+Q_{\rm obs})/2\).
 The attenuated alternative uses \(P_{\rm att}=(3P_{\rm obs}+Q_{\rm obs})/4\) and
 \(Q_{\rm att}=(P_{\rm obs}+3Q_{\rm obs})/4\). The equal-mean shape alternative projects
 the empirical contrast onto bounded scores orthogonal to constants
 and glucose in \(L^2(R)\). Both alternatives have pooled marginal \(R\) and kernel mean distance \(0.177457\), half the original contrast. The attenuated alternative has a mean difference of \(8.470\) mg/dL, and the shape alternative has equal means. Supplement Section~S8.5 gives the construction.
 
 We use the Gaussian kernel \(k(x,y)=\exp\{-(x-y)^2/(2\cdot25^2)\}\),
 nominal level \(0.05\), sample sizes
 \(15,25,40,60,90,135,200,300,450,675\), and
 \(B=\lfloor N^{1/3}\rfloor\).
 For each alternative, we hold the marginals fixed and compare
 independence with maximum-trace coupling. This coupling maximizes
 the trace of the feature contrast covariance. The Gaussian quantile
 also depends on how that variance is distributed across directions.
 Each configuration uses 300 independent cohorts.
 
 \emph{Full-Strict}, \emph{Full-Spectral} and \emph{Full-Transport} use the same \(T_N\), with a diameter-based cutoff
 (Theorem~\ref{thm:full-finite}), a spectral cutoff from \(\hat Q_b\), and a transport cutoff from \(\hat H\), respectively. The two Gaussian rules share 399 reference draws and use the 380th order statistic of their respective reference values. We also include two scalar benchmarks. \emph{Full-DKW} rejects if the band in \eqref{eq:paired-dkw-band} excludes zero at any glucose threshold. \emph{Mean-Envelope} uses an upper bound on the variance of the contrast to test equality of means (Supplement Section~S8.6). 

\subsection{Native sensitivity and the gain from transport calibration}

\begin{figure}[htbp]
\centering
\includegraphics[width=.97\linewidth]{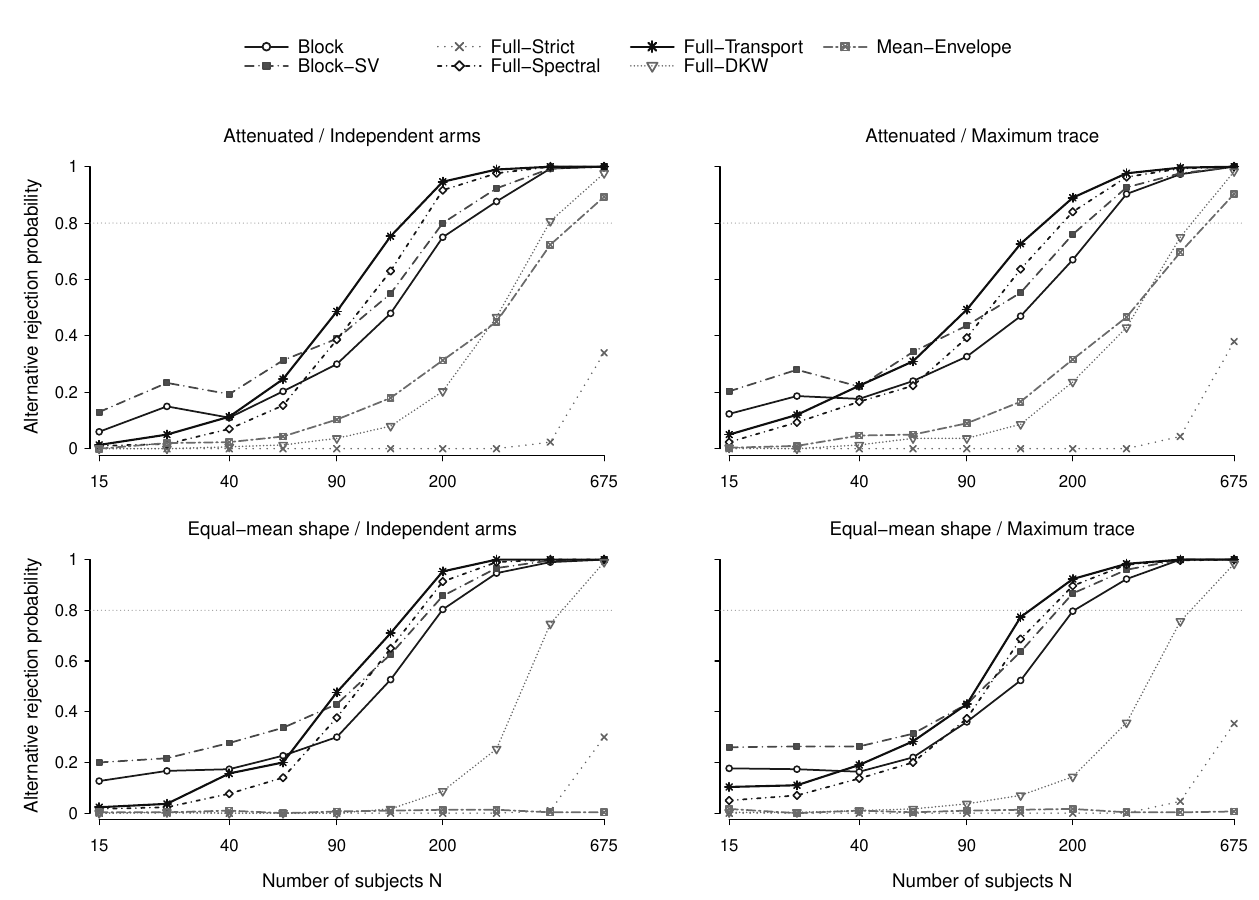}
\caption{Native rejection frequencies for two alternatives with the same
kernel mean distance and pooled marginal. Each point uses 300 shared
cohorts. The horizontal line marks 80\%. Confidence intervals and all
replicate scores are supplied. The guarantee differs across rules.}
\label{fig:moderate-shape}
\end{figure}

Fig.~\ref{fig:moderate-shape} reports native rejection frequencies, computed with each method's original cutoff. Under the symmetrized empirical paired law, independence,
and maximum-trace coupling, the largest null rejection rates
are \(16/300\) (5.3\%) for Full-Transport (pointwise 95\% interval \([0.031,0.085]\)), \(0.117\) for Block, and \(0.167\) for Block-SV. Full-Strict and Full-DKW have finite-sample guarantees. The guarantees for the Gaussian and Mean-Envelope rules are asymptotic. See Supplement
Section~S8.1 for the full comparison.

Full-Transport and Full-Spectral use the same statistic with nested decisions. Table~\ref{tab:moderate-gain} reports their paired power gain at \(N=135\), with simultaneous intervals covering all forty size--alternative--coupling cells.

\begin{table}[htbp]
\centering
\small
\setlength{\tabcolsep}{4pt}
\caption{Native Gaussian rules at \(N=135\). 
Empirical size is the percentage of rejections among 300 null
cohorts per coupling.
Power gains and their simultaneous 95\% Monte Carlo intervals
are in percentage points.}
\label{tab:moderate-gain}
\begin{tabular}{@{}llrrrrl@{}}
\toprule
& & \multicolumn{2}{c}{Estimated power (\%)}
  & \multicolumn{2}{c}{ \text{Empirical size (\%)}}& \\
\cmidrule(lr){3-4}\cmidrule(lr){5-6}
Alternative & Coupling & Spectral & Transport
  & Spectral & Transport & Gain (interval) (\%)  \\
\midrule
Attenuated       & Independent   & 63.0 & 75.3 & 0.3 & 0.7 & 12.3 (7.0,19.5) \\
Attenuated       & Maximum trace & 63.7 & 72.7 & 3.7 & 5.3 &  9.0 (4.5,15.5) \\
Equal-mean shape & Independent   & 65.0 & 71.0 & 0.3 & 0.7 &  6.0 (2.5,11.7) \\
Equal-mean shape & Maximum trace & 68.7 & 77.3 & 3.7 & 5.3 &  8.7 (4.3,15.1) \\
\bottomrule
\end{tabular}
\end{table}

At \(N=135\), Block ranges from 0.470 to 0.527. For the equal-mean shape alternative, Full-Transport rejects at frequencies 0.710 and 0.773, versus 0.010 and 0.013 for the mean rule and 0.017 and 0.070 for DKW. 
In the shape experiment, the two distributions have the same
mean, so Mean-Envelope tests a true null. Full-DKW measures the
largest absolute difference between the marginal cumulative distribution functions and controls size at every sample size. 

\subsection{Sample-size thresholds and reference-family calibration}

With native cutoffs, both Gaussian rules reach 80\% estimated
power at \(N=200\) in all four settings. The simultaneous lower
bounds reach 80\% at the same size except for Full-Spectral under
the attenuated maximum-trace alternative, which needs \(N=300\)
(Table~\ref{tab:moderate-n80}).

\begin{table}[htbp]
\centering
\small
\setlength{\tabcolsep}{4pt}
\caption{First tested sample size reaching 80\% estimated power at the
native cutoff. Parentheses give the first size at which the
simultaneous lower confidence bound reaches 80\%. Brackets
give the null rejection percentage among 300 cohorts at the
parenthesized size. I and T denote independence and maximum-trace coupling. A dash marks an unmet target through \(N=675\).}
\label{tab:moderate-n80}
\begin{tabular}{@{}lrrrr@{}}
\toprule
Rule & Attenuated I & Attenuated T & Shape I & Shape T \\
\midrule
Block
  & 300 (300) {[1.7\%]}
  & 300 (300) {[3.0\%]}
  & 200 (300) {[1.7\%]}
  & 300 (300) {[3.0\%]} \\
Block-SV
  & 200 (300) {[1.7\%]}
  & 300 (300) {[5.3\%]}
  & 200 (300) {[1.7\%]}
  & 200 (300) {[5.3\%]} \\
Full-Strict
  & -- & -- & -- & -- \\
Full-Spectral
  & 200 (200) {[0.7\%]}
  & 200 (300) {[1.7\%]}
  & 200 (200) {[0.7\%]}
  & 200 (200) {[2.0\%]} \\
Full-Transport
  & 200 (200) {[1.0\%]}
  & 200 (200) {[3.0\%]}
  & 200 (200) {[1.0\%]}
  & 200 (200) {[3.0\%]} \\
Full-DKW
  & 450 (675) {[0.3\%]}
  & 675 (675) {[0.3\%]}
  & 675 (675) {[0.3\%]}
  & 675 (675) {[0.3\%]} \\
Mean-Envelope
  & 675 (675) {[1.7\%]}
  & 675 (675) {[1.0\%]}
  & -- & -- \\
\bottomrule
\end{tabular}
\end{table}

We recalibrate Block, Block-SV, Full-Spectral and Full-Transport on the same three reference null laws. This checks whether Gaussian rules still reach 80\% power at smaller sample sizes. For each method, the score is statistic divided by native cutoff. At each sample size, we simulate 499 null cohorts under each of the three reference laws. For each method, we take the 475th smallest score under each law and use the largest of the three cutoffs on independent evaluation cohorts. For each of the three specified reference laws, the null rejection probability is at most \(0.05\) after averaging over the calibration samples.


After recalibration, both Gaussian rules first reach 80\% estimated power at \(N=135\), 200, 135, 135, in the column order of Table~\ref{tab:moderate-n80}. Block and Block-SV reach the target at \(N=300,300,200,200\). Using the simultaneous lower confidence bound, the first sizes are \(N=200\) for both Gaussian rules and \(N=300\) for both block rules in all four settings. The Gaussian rules reach the target earlier under the common recalibration protocol. These thresholds compare the complete procedures, whose attained sizes can still differ. The paired native comparison in Table~\ref{tab:moderate-gain} isolates the effect of changing the cutoff for the same full-sample statistic.

\subsection{Five-dimensional shape, location and scale changes}
\label{sec:multivariate-checks}

%
%
%
Rotating the second marginal of a five-dimensional Gaussian
mixture by \(\pi/6\) preserves its mean and covariance.
Full-Spectral and Full-Transport share the statistic (Gaussian bandwidth 2.5), 500 cohorts per cell, and 399 reference draws.
Full-Transport lowers all 9,000 cutoffs, with median reductions
of 12.8--13.7\% across cells. Both rules first reach 80\%
estimated power at \(N=300\), with transport gains of 5.2, 3.4,
and 4.0 percentage points at \(\rho=-0.45,0,0.45\).
The symmetrized null is independent at all three values.
The empirical null rejection rates are 0--0.4\% for Full-Spectral
and 0--0.6\% for Full-Transport. Supplement
Table~S8 gives counts and intervals.

\begin{figure}[htbp]\centering
\includegraphics[width=.95\linewidth]{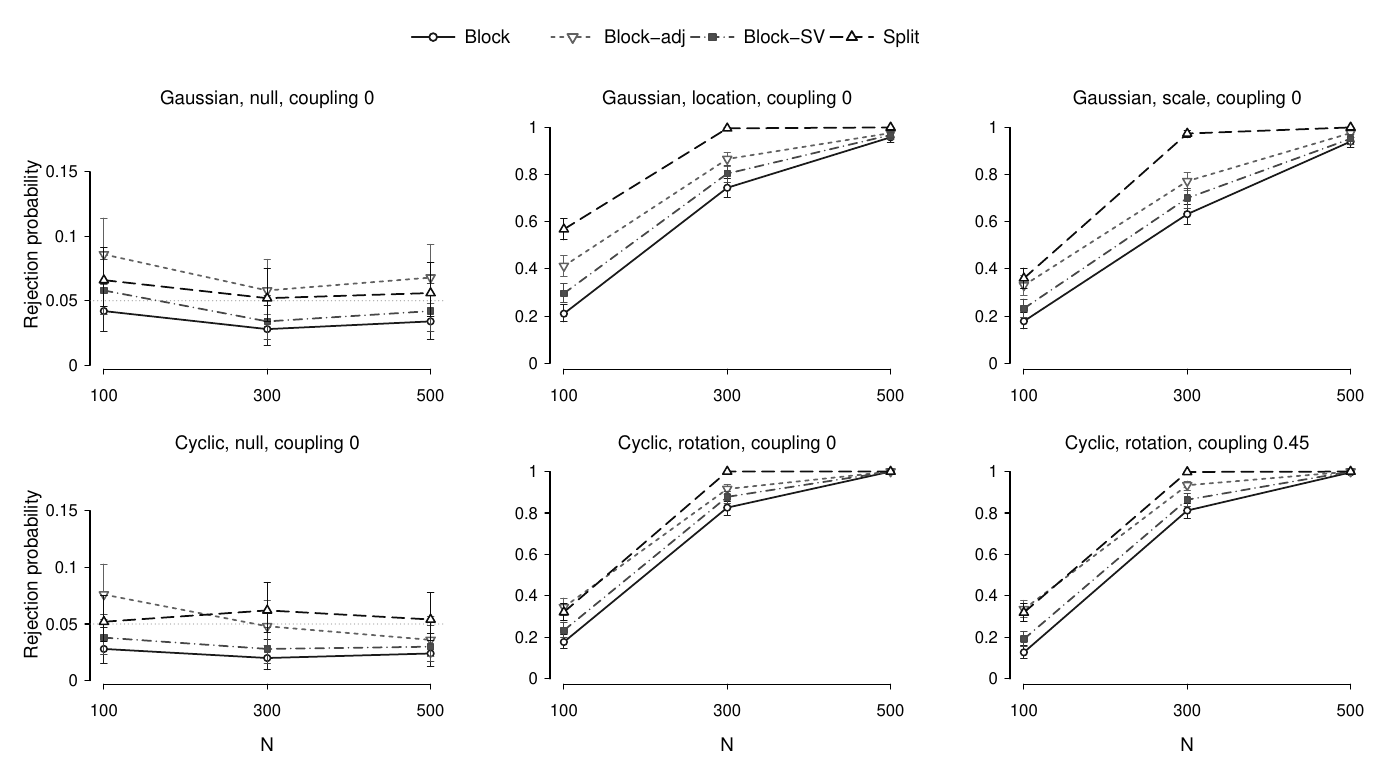}
\caption{Five-dimensional block comparisons. Error bars are pointwise
95\% exact binomial Monte Carlo intervals. The two rightmost cyclic
panels use different couplings of the same rotation alternative.}
\label{fig:continuous-confirm}
\end{figure}

The distance-based checks also include correlated Gaussian pairs with a location shift \(0.2 1_5\) or a scale factor 1.25 (Supplement Section~S8.10). With 4, 6 and 7 blocks at \(N=100,300,500\), the 18 null-cell rejection ranges are 0.012--0.060 for Block, 0.016--0.086 for Block-SV, 0.026--0.130 for Block-adj and 0.010--0.128 for Split (see Supplement Table S7 for cell-by-cell null counts). At \(N=500\), all four rules detect the cyclic rotation in at least 99.6\% of cohorts (Fig.~\ref{fig:continuous-confirm}). The higher maximum null rejection rate for Block-adj reflects the cutoff change. Under the four moderate alternatives of Table~\ref{tab:moderate-n80}, Full-Strict never reaches 80\% estimated power through \(N=675\), despite its minimax rate. A rate guarantee alone does not specify a usable sample size. Supplement Section~S8.16 reports sensitivity analyses varying the block numbers in the five-dimensional models and
the kernel family and bandwidth in the glucose model.

\subsection{Local detection as the number of blocks grows}\label{sec:binary-growing-n}
\begin{figure}[htbp]\centering
\includegraphics[width=.97\linewidth]{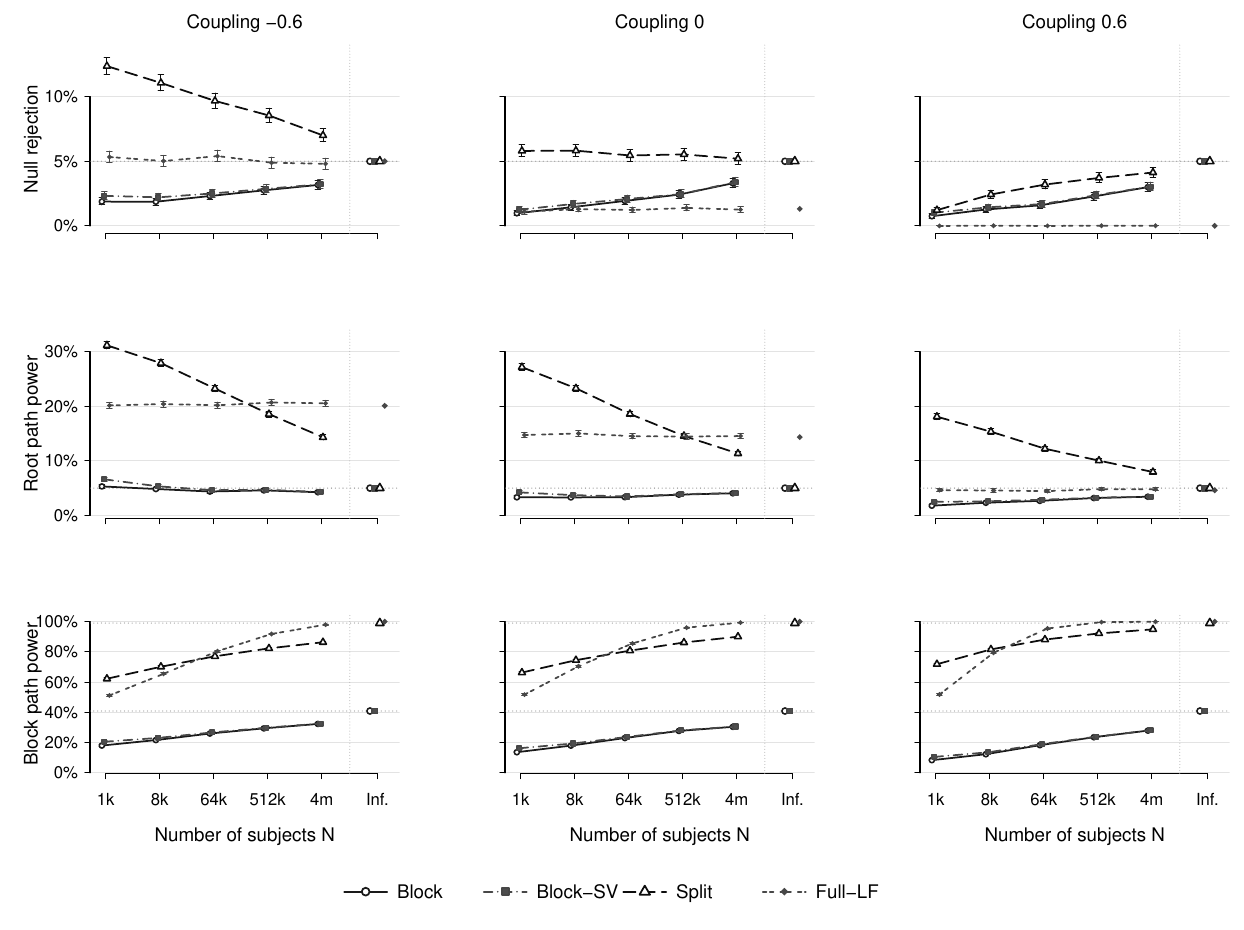}
\caption{Null rejection and average power against opposite shifts in the binary experiment. Columns give the three sign covariances. Whiskers are pointwise 95\% binomial Monte Carlo intervals. Symbols at infinity are analytic limits. The vertical scale differs by row.}\label{fig:binary-growing}
\end{figure}

Does a root-\(N\) shift still give useful power when the null rejection probability approaches 0.05? In \eqref{eq:main-finite-alphabet-table}, set \(a=1\), \(C=\vartheta_{\rm cov}/4\) for \(\vartheta_{\rm cov}\in\{-0.6,0,0.6\}\), and \(B=\lfloor N^{1/3}\rfloor\).
Compare the null with sign-mean differences of \(\pm2/\sqrt N\)
and \(\pm2B^{1/4}/\sqrt N\). Fig.~\ref{fig:binary-growing}
shows five sizes with 10,000 cohorts per direction. Full-LF rejects when \(\sqrt N|\bar X-\bar Y|>\sqrt{3.2}\,z_{1-\alpha/2}\),
where \(3.2\) is the largest limiting null variance over the coupling range (Supplement Section~S8.14 and Table~S9).

%
At four million subjects (\(B=158\)), Block rejects in
3.0--3.3\% of null cohorts and 3.4--4.3\% on the root-\(N\) path,
against 5\% limits. On a stronger path, Block reaches
27.9--32.3\% and Split reaches 86.4--94.9\%, compared with
limits 40.9\% and 99.1\%. Split's empirical size is
4.1--7.0\%. At \(\vartheta_{\rm cov}=-0.6,0,0.6\), Full-LF has limiting
sizes 5.00\%, 1.32\%, and 0.009\%, and root-\(N\) powers
20.10\%, 14.35\%, and 4.61\%. Thus allowing conservatism preserves local power for some couplings; it does not ensure power above 5\% for each coupling at this signal. The finite grid shows the
detection scales in Theorems~\ref{thm:main-finite-alphabet}
and~\ref{thm:main-general-local}.

\FloatBarrier

\section{What remains inferable after links are removed}
\label{sec:nhanes-ogtt-ordering}
We reconstructed the fasting and two-hour postchallenge glucose cohort in the 2015--2016 National Health and Nutrition Examination Survey from the official \texttt{GLU\_I.xpt} and \texttt{OGTT\_I.xpt} files \citep{NCHSChallenge2018,NCHSFasting2018}. Of 2084 complete pairs, 2081 had a recorded full drink and a challenge-to-measurement interval of 105--135 minutes. We masked participant identifiers after constructing the cohort. The fasting and postchallenge means are 102.56 and 119.50 mg/dL, with standard deviations 18.91 and 49.59. Their 10th, 50th and 90th marginal quantiles are 89, 100 and 117 versus 77, 108 and 174 mg/dL.

Even without the links, the marginal counts force changes in both directions. At any threshold, subtracting the fasting count at or below the threshold from the postchallenge count gives the number of downward crossings minus the number of upward crossings. At 84 mg/dL, 91 fasting and 381 postchallenge measurements are at or below the threshold. Under every possible pairing, at least
 \(381-91=290\) participants therefore crossed down to 84 mg/dL or below. At 115 mg/dL the corresponding counts are 1857 and 1220: at least \(1857-1220=637\) participants crossed upwards, from at or below 115 to above it. The marginal lists bound how many participants in the observed cohort crossed the threshold in each direction. We would need the original links to identify who crossed each threshold and count exactly how many crossed in each direction.

For inference on the marginal distribution functions, applying the Dvoretzky--Kiefer--Wolfowitz inequality separately to each marginal
\citep{Massart1990} and taking a union bound gives
\begin{equation}\label{eq:paired-dkw-band}
 \text{pr}\left\{\sup_t|\hat F_Y(t)-\hat F_X(t)
                    -\{F_Y(t)-F_X(t)\}|
       \le2\sqrt{\frac{\log(4/\alpha)}{2N}}\right\}\ge1-\alpha.
\end{equation}
%
Under independent subjects, the band applies to every within-pair
coupling and covers all thresholds, including those selected for
display. At level 0.05 its half-width is 0.065. The postchallenge
minus fasting cumulative distribution function differences are \(0.139\) at 84 mg/dL and
\(-0.306\) at 115 mg/dL, with bands \([0.074,0.204]\) and
\([-0.371,-0.241]\). For any coupling,
\[
 F_Y(t)-F_X(t)=
 \text{pr}(U>t,V\le t)-\text{pr}(U\le t,V>t).
\]
The band gives simultaneous 95\% lower confidence bounds of
7.4\% for downward crossing at 84 mg/dL and 24.1\% for upward
crossing at 115 mg/dL. The two cumulative distribution functions cross, ruling out first-order
stochastic dominance in either direction and thus a pure
location shift. These probability statements use the independent-subject model for the unweighted cohort.

\begin{figure}[htbp]\centering
\includegraphics[width=.85\linewidth]{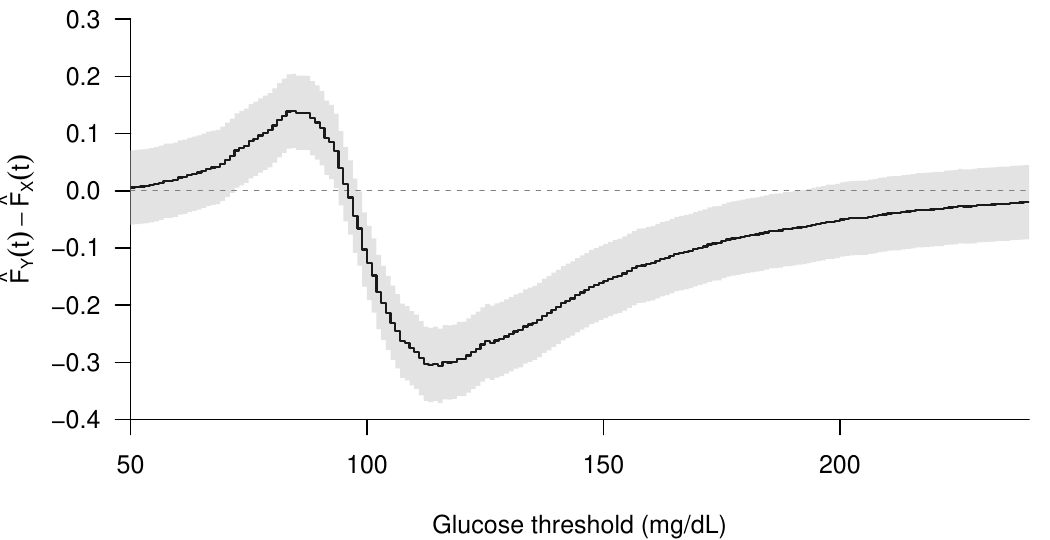}
\caption{Difference between marginal distribution functions with the simultaneous 95\% band in
\eqref{eq:paired-dkw-band} under the independent and identically distributed subject model. The display is
restricted to 50--240 mg/dL; calculations retain all observations. Crossing remains after the band is taken into account.}
\label{fig:nhanes-cdf-band}
\end{figure}

For the Gaussian kernel of Section~\ref{sec:verify}, the pooled empirical distribution has $239$ support points and yields $T_N = 262.130$. 
An integer-verified primal--dual certificate places \(\tau(\hat R)\) in the interval \([1.144905155742,\,1.144905156523]\), whose width is less than \(8\times10^{-10}\). The spectral trace bound is \(4\operatorname{tr}(\hat\Sigma)\approx1.556212\). The transport certificate lowers this bound by about \(0.411307\), or \(26.4\%\). Using \(99{,}999\) shared Gaussian reference draws, the transport calibration lowers the \(0.05\)-level cutoff from \(4.001\) to \(3.503\), a reduction of \(12.4\%\). The analytic cutoff is \(\hat c_+=8.272\), consistent with the low effective rank of the feature covariance in this univariate example. All three cutoffs lead to rejection of marginal homogeneity.
%

\section{Discussion}\label{sec:conc}

Hidden pairing preserves the marginal contrast but changes its
uncertainty. Theorem~\ref{thm:main-finite-alphabet} shows what it can
cost to make a test asymptotically similar: over the specified open
families, power against opposite root-\(N\) shifts averages to the
nominal level. If level control is the goal, root-\(N\) detection
remains possible. Theorems~\ref{thm:reflection-gap} and
\ref{thm:full-transport} show when the spectral envelope is attainable
and how marginal geometry can tighten it. The factor \(B^{1/4}\) is
the detection cost of the blocking constructions studied here; the
optimal rate among all asymptotically similar tests remains open.

The trace optimizer need not maximize the Gaussian quantile. The
hybrid and diffuse-spectrum calibrations serve different regimes;
neither bound is guaranteed tight at intermediate effective ranks.
Selecting their smaller realized cutoff requires additional analysis. Neither Gaussian validity nor numerical certification supplies a
finite-sample level guarantee. With the two-term denominator in \eqref{eq:method-Block-statistic}, regularized Block is a strictly increasing transformation of ordinary studentization at the same $O(Nm)$ computational cost, equivalent to raising the normal cutoff slightly at finite block
counts without guaranteeing uniformly better calibration.

The empirical gains concern the specified models. The glucose counts
bound how many participants crossed each threshold without identifying
them or estimating survey-weighted population effects. Tighter finite-sample
calibration and scientifically justified coupling restrictions are
natural ways to reduce the cost of inference after linkage removal.

\section*{Declaration of the use of generative AI and AI-assisted technologies}
Generative AI tools Grammarly and ChatGPT (GPT-5) were occasionally used for language editing and proofreading, and Codex for code checking. After using these tools, the authors reviewed and edited the content as needed and take full responsibility for the content of the publication.

\section*{Acknowledgement}
The authors acknowledge support from the National Natural Science Foundation of China \\(No.~12371265, 12501360), the Fundamental and Interdisciplinary Disciplines Breakthrough Plan of the Ministry of Education of China (No.~JYB2025XDXM904), and the Natural Science Foundation of Shanghai (No.~24ZR1455200), the Youth Innovation Fund of the University of Science and Technology of China (No.~WK2042026010).

\section*{Supplementary material}
The Supplementary Material gives proofs, the five-dimensional counts, the binary path results and the numerical protocols. Accompanying code provides the simulation configurations, replicate scores, transport certificates and glucose cohort construction.

\bibliographystyle{plainnat}

\begingroup
\expandafter\def\csname nchs-dataset@NCHSChallenge2018\endcsname{}
\expandafter\def\csname nchs-dataset@NCHSFasting2018\endcsname{}
\let\origbibitem\bibitem
\RenewDocumentCommand{\bibitem}{o m}{%
  \IfNoValueTF{#1}{\origbibitem{#2}}{\origbibitem[#1]{#2}}%
  \ifcsname nchs-dataset@#2\endcsname
    \mbox{[dataset]}\space
  \fi
}
\bibliography{references}
\endgroup
\end{document}